%% file: main.tex
\documentclass[sigconf,10pt,nonacm]{acmart}

\usepackage{booktabs}
\usepackage{amsmath}
\usepackage{url}
\usepackage{subcaption}
\usepackage{multirow}
\usepackage{siunitx}
\usepackage{tabularx}
\usepackage{xspace}
\usepackage{balance}
\usepackage{array}
\usepackage[font={footnotesize,bf},labelfont=bf]{caption}
\usepackage{enumitem}
\usepackage{algorithm}
\usepackage{algpseudocode}
\setlist[itemize]{leftmargin=*}

\newcommand{\fakeparagraph}[1]{\vspace{.5mm}\noindent\textbf{#1.}}
\newcommand{\fakepar}[1]{\fakeparagraph{#1}}

\renewcommand\footnotetextcopyrightpermission[1]{}

\makeatletter
\renewcommand\section{\def\@toclevel{1}%
  \@startsection{section}{1}{\z@}%
  {-.45\baselineskip \@plus -1\p@ \@minus -.2\p@}%
  {.1\baselineskip}%
  {\ACM@NRadjust\@secfont}}
\renewcommand\subsection{\def\@toclevel{2}%
  \@startsection{subsection}{2}{\z@}%
  {-.45\baselineskip \@plus -1\p@ \@minus -.2\p@}%
  {.1\baselineskip}%
  {\ACM@NRadjust\@subsecfont}}
\makeatother

\begin{document}
\title[Repurposing Microcontroller Graphics Engines for Deep Learning Inference]{Repurposing Microcontroller Graphics Engines for Deep Learning Inference}

\author{%
  Savitha Viswanadh Kandala,
  Rajashekar Reddy Chinthalapani,
  Supun Kuruppu,
  Aditya Anirudh Jonnalagadda,
  Ambuj Varshney%
}
\affiliation{%
  \institution{National University of Singapore}
  \country{}}

\email{%
  {viswanadh, rajashekar.c, skuruppu, aditya.anirudh}@u.nus.edu,
  ambujv@nus.edu.sg%
}

\renewcommand{\shortauthors}{Kandala et al.}

\begin{abstract}
\input{sections/abstract}

\end{abstract}

\maketitle

\input{sections/intro}

\input{sections/related}
\input{sections/system}
\input{sections/layers}
\input{sections/compiler}

\input{sections/eval}

\input{sections/discussion}

\begin{acks}
This work is funded by a Startup Grant from ODPRT~(A-8000277-00-00), unrestricted gifts from Google through its Research Scholar Program~(A-8002307-00-00-00) and TPU Builders Program~(A-8004887-00-00), all hosted at the National University of Singapore.
\end{acks}

\bibliographystyle{ACM-Reference-Format}
\balance
\bibliography{references}

\appendix
\input{sections/appendix}

\end{document}

%% file: sections/abstract.tex
Modern wearable devices and home appliances increasingly incorporate display screens to visualize information. These displays are driven by a graphics engine on the device's microcontroller (MCU), which primarily render the visual outputs. However, this hardware sits idle whenever the screen is off or static, which accounts for most of the device's runtime. We argue that this hardware can be repurposed to serve as an accelerator for processing tasks such as deep learning (DL) inference. Although desktop and mobile GPUs are widely used for computations, repurposing MCU graphics engines (GEs) for such workloads is, to our knowledge, unexplored.

To address this, we characterise five GEs on four commodity MCUs and demonstrate how their drawing operations can support core DL layers, including convolutions, activations, and pooling. Following this characterisation, we develop a compiler that maps DL model operations across the CPU and GEs to optimise for latency, energy, or CPU busy time within a specified accuracy limit. Across eight sensing models spanning audio, vision, and motion, the resulting executions run 1.16$\times$ to 1.47$\times$ faster, consume 1.17$\times$ to 1.30$\times$ less energy, and reduce CPU busy time by 1.28$\times$ to 1.80$\times$ on average, depending on the board, compared with SIMD-optimised CPU-only execution. Furthermore, a camera-and-display prototype confirms that offloading inference to the GE does not contend with the display operations. In a smart-glasses use case, the GE also complements an on-chip NPU by preparing camera frames, increasing the frame rate by 5.2$\times$ while leaving the CPU free 96\,\% of the time. The compiler is open source at \mbox{\url{https://github.com/VIS-WA/gfxc}}.

%% file: sections/intro.tex
\section{Introduction}
\label{sec:intro}

\begin{figure}[t]
  \centering
  \includegraphics[width=\columnwidth]{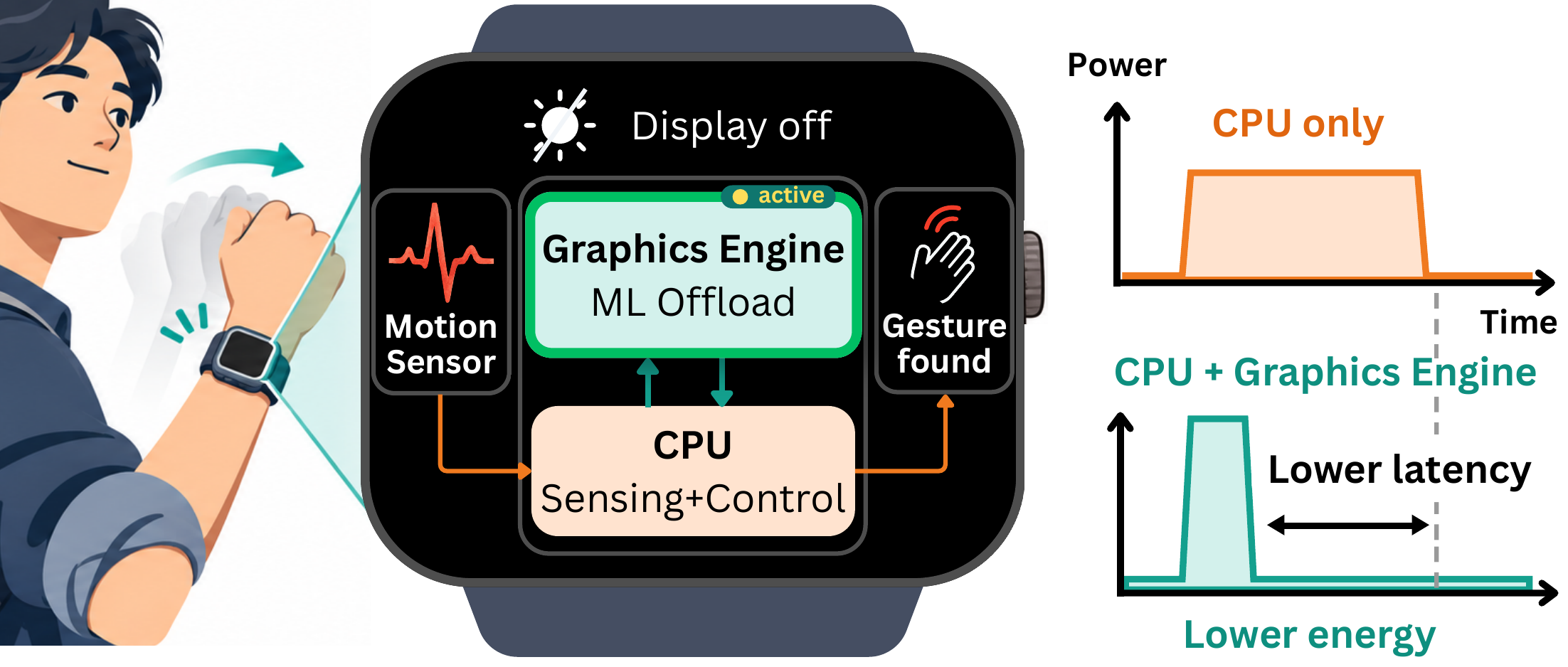}
  \vspace{-6mm}
  \caption{A wearable recognises a gesture while its display is off. The idle graphics engine (GE) executes selected deep-learning layers alongside the CPU, reducing inference latency and energy while freeing CPU time for sensing, communication or sleep.}
  \label{fig:teaser}
  \vspace{-4mm}
\end{figure}

Everyday devices increasingly interpret what they sense on the device itself. A smartwatch recognises a gesture, smart glasses detect an approaching person, and a thermostat identifies a person entering a room. To enable such capabilities, these devices often run deep learning (DL) models on a microcontroller (MCU), the same low-power processor that reads the sensors, maintains radio links and updates the display~\cite{david2021tflm,lin2020mcunet,banbury2021mlperftiny}. Often, the MCU is either the sole processing element~\cite{ambiq_thinkar_ailens_2025,brilliant_halo_hw_2025,st_metabounds_stm32n6_2025} or serves as an always-on processor while an application processor sleeps~\cite{nxp_ai_glasses_blog_2025}.

On a single-core MCU, sensing, radio, and inference tasks all compete for the same CPU~\cite{levy2017tock,hill2000tinyos,le2026tinymlsched}. While radio and sensing events recur every few to tens of milliseconds~\cite{bluetooth2016core50}, a single inference can occupy the CPU for tens to hundreds of milliseconds and must therefore be scheduled around them~\cite{sutton2015bolt}. To ease this contention, faster CPUs and SIMD or vector extensions shorten inference, yet all the tasks still share the same core, and frequent inference leaves fewer chances to sleep. A common alternative is to add dedicated hardware: a second MCU~\cite{mPlatform,sutton2015bolt,hester2016amulet}, a radio core~\cite{nordic_nrf5340_pb} or a neural processing unit (NPU)~\cite{moss2022max78000,millar2025unpu}. These choices require extra hardware within tight power, area and cost budgets.

However, we observe that many MCUs targetting devices with displays already include a graphics peripheral that can copy, blend, and scale images, so the CPU itself does not have to draw. It is referred to as the Pixel Processing Pipeline/Accelerator~\cite{nxp_rt1050,espressif2026idfppa} or a 2.5D GPU~\cite{st_stm32n6_ds,nxp_rt700,ambiq_apollo510_ds} depending on the vendor. We refer to these peripherals as \emph{graphics engines} (GEs). Traditionally, a GE serves only the display: it draws the user interface and, in embedded vision, resizes camera frames and converts their colour format~\cite{renesas_ra8d1_blog_2023,st_um2611_2021,nxp_an13924_2023}. The display, however, is static or off most of the time: a smartwatch monitors motion with its screen dark, and in daily use, smartwatch screens are active only 2\% of the time~\cite{liu2017smartwatch}. As a result, the GE— a peripheral the device has already paid for—sits idle most of the time while the CPU remains burdened by inference and system tasks. To our knowledge, no work has used it for DL inference.

This raises our research question: \emph{Can the idle GEs already present in MCUs be repurposed for DL inference, and when does doing so pay off?} Figure~\ref{fig:teaser} illustrates the opportunity: the GE helps recognise a gesture while the display is off, without adding any hardware to the device.

Our key observation is that a GE's drawing operations already perform the arithmetic that DL layers need. Blending two images scales and adds pixel values, the core of a weighted sum; a colour lookup applies a function to each value; and image scaling averages neighbouring values. Numerical computation through drawing operations has a long history on desktop graphics hardware~\cite{larsen2001matmul,owens2007survey}. We apply this idea to MCU GEs: by storing tensor values in pixel channels and composing drawing operations, we can perform convolutions, activations and pooling. For suitable layers, this can reduce latency and energy while leaving the CPU available for other tasks or sleep. However, turning these operations into an inference system raises three challenges.

\fakepar{Challenges} First, graphics capabilities alone do not establish the cost of using a GE for inference. Offloading also requires CPU work to arrange data and submit commands, incurs memory contention and power transitions, and changes when the CPU can sleep. These costs can outweigh faster GE arithmetic. Second, the drawing operations we use act on unsigned 8-bit colour channels with saturation and fixed rounding. Quantised DL layers, however, need signed weights and wider intermediate sums~\cite{jacob2018quantization}. Mapping them to drawing operations can require extra CPU steps and change the model's outputs. Third, the choices interact across layers: keeping data in image format can avoid a conversion, buffer placement affects contention, and whether it pays to power the GE off between two GE steps depends on how long the CPU runs in between. We call this set of choices for a whole model a \emph{plan}. The best plan depends on board, model and objective: freeing the most CPU time need not minimise energy.

\fakepar{Our approach} We present, to our knowledge, the first study of executing DL layers through MCU GE drawing operations, together with an open-source compiler that generates CPU--GE execution plans (Figure~\ref{fig:workflow}). We identify GEs in at least 27 MCUs, organise them into three tiers and characterise five engines on four MCUs from four vendors. We measure how clocks, command overhead, memory access and power states affect their use for computation. We then develop mappings for core DL layers and input preprocessing. Some mappings reproduce CPU outputs exactly; others introduce numerical error that must be assessed at the model level. We then build a compiler that uses measurements collected once per board to predict execution costs, including data conversion, command submission, memory contention and power transitions. It jointly chooses layer implementations, buffer locations, GE power states and CPU sleep states. It minimises latency per inference, energy over one input period or CPU busy time per inference, subject to memory limits and finishing before the next input. Approximate plans must pass model-level accuracy and output-agreement checks using bit-exact GE simulation on calibration inputs. The compiler emits C code that runs the plan on the MCU.

The opportunity also extends to MCUs with an NPU. GEs already resize camera frames and convert colour formats for vision~\cite{renesas_ra8d1_blog_2023,nxp_an13924_2023}. In our pipeline, the GE also performs the final conversion to the model's 8-bit input and writes directly into the NPU's input buffer. Frame preparation then overlaps with inference. For an always-on person-detection workload representative of smart glasses, measurements of the complete pipeline on the RA8P1 show 5.2$\times$ the throughput and a 4.8$\times$ reduction in MCU energy per frame compared with CPU-based preparation. CPU busy time falls from 6.5\,ms to 0.05\,ms per frame. A separate prototype with a camera and display runs inference alongside a live UI while meeting display deadlines, showing that inference can share the GE with its original workload.

\fakepar{Summary of Contributions} We make four contributions:

\begin{itemize}
  \item \textbf{GE survey and characterisation.} We classify MCU GEs into three tiers and characterise five engines on four MCUs to identify when offloading is worthwhile (\S\ref{sec:system}).

  \item \textbf{DL mappings and compiler.} We map DL layers to drawing operations and build an open-source compiler that splits models between the CPU and GEs using measured costs and an accuracy tolerance (\S\ref{sec:layers}, \S\ref{sec:compiler}).

  \item \textbf{Measured gains across models and MCUs.} We evaluate eight models on four MCUs against SIMD-optimised CPU libraries. Board-average speedups are 1.16--1.47$\times$, energy efficiency improves by 1.17--1.30$\times$, and CPU busy time falls by factors of 1.28--1.80 (\S\ref{sec:eval}).

  \item \textbf{GE support for NPUs and live UIs.} GE-based frame preparation increases person-detection pipeline throughput by 5.2$\times$ over CPU-based preparation. We also demonstrate inference alongside a live UI while meeting display deadlines on a camera and display prototype (\S\ref{sec:eval}, \S\ref{sec:usecase}).
\end{itemize}

%% file: sections/related.tex
\section{Related Work}
\label{sec:related}

\fakepar{Computing through graphics operations} Numerical computation through graphics operations predates modern GPU compute APIs. Haeberli and Akeley's accumulation buffer combined weighted images for rendering~\cite{haeberli1990accum}. Hopf and Ertl accelerated 3D convolutions using the hardware's image filtering and blending~\cite{hopf1999conv}. Larsen and McAllister implemented matrix multiplication through texture modulation and additive blending on graphics hardware with 8-bit inputs and outputs, scaling contributions to avoid saturation~\cite{larsen2001matmul}. Strzodka explored 16-bit operations on RGBA8 textures~\cite{strzodka2002virtual16}. These works establish both the principle of computing through rendering and the importance of numerical precision. We build on this principle to run DL layers with the drawing operations of MCU GEs, characterise their arithmetic and costs, and coordinate them with the CPU.

\begin{figure}[t]
  \centering
  \includegraphics[width=0.8\columnwidth]{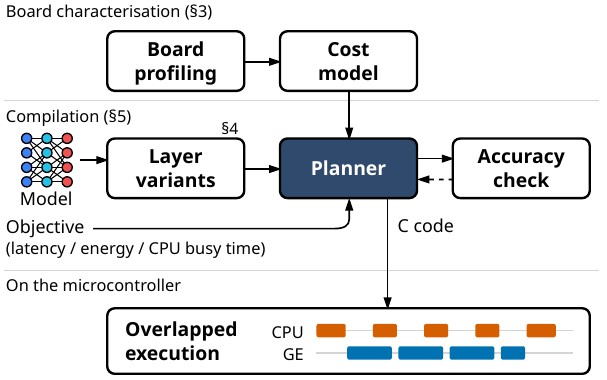}
  \vspace{-3mm}
  \caption{Overview of the system. Once per board, we profile the GEs and build a cost model. For each model, the planner chooses a plan for the given objective; in bounded mode, an accuracy check returns plans that exceed the tolerance. The generated C code runs on the MCU; the CPU and GE take turns and overlap in tiled layers.}
  \label{fig:workflow}
  \vspace{-6mm}
\end{figure}

\fakepar{Inference and co-execution on mobile GPUs} DeepMon offloads convolutional layers to smartphone GPUs for continuous vision~\cite{huynh2017deepmon}. ShaderNN implements inference using fragment and compute shaders~\cite{xie2024shadernn}, while FyuseNet multiplies in shaders and accumulates through the GPU's blending hardware~\cite{fyusenet}. Cooperative execution also has close precedents. $\mu$Layer distributes a layer's output channels between the CPU and GPU and uses processor-friendly numerical formats~\cite{kim2019mulayer}. CoDL splits individual operators between the two processors, choosing partition dimensions and ratios with a latency predictor that accounts for concurrency and data-sharing costs~\cite{jia2022codl}. Our system shares the goal of exploiting heterogeneous execution resources. It constructs GE computations from drawing commands, without custom shader kernels, and accounts for the resulting saturation, rounding and accuracy effects when selecting CPU--GE plans.

\fakepar{MCU NPUs and graphics-assisted preprocessing} Dedicated neural accelerators provide another route to efficient inference. Moss et al. characterise the MAX78000's CNN accelerator~\cite{moss2022max78000}, while Millar et al. compare MCU-scale NPUs, including the MAX78000 and an Ethos-U55 platform~\cite{millar2025unpu}. These accelerators add dedicated silicon; we instead use a GE that is already present on many MCUs, and show that it also complements an NPU.

Graphics-assisted input preparation is already used in embedded vision. Renesas, ST and NXP document pipelines that use graphics peripherals for image resizing or pixel-format conversion~\cite{renesas_ra8d1_blog_2023,st_um2611_2021,nxp_an13924_2023}. In Renesas's RA8D1 example, the GE resizes and converts an image to ABGR8888, after which software converts it to the model's input format~\cite{renesas_ra8d1_blog_2023}. Our RA8P1 case study uses GE resizing and lookup-table conversion to write the required 8-bit input directly into the NPU's input buffer, and overlaps preparation of the next frame with inference on the current frame. We measure the resulting throughput, energy and NPU utilisation over the complete pipelined loop (\S\ref{sec:usecase}).

\fakepar{MCU compilers and accuracy-aware planning} TensorFlow Lite Micro provides an embedded inference runtime~\cite{david2021tflm}, with optimised CPU kernels available through libraries such as CMSIS-NN~\cite{lai2018cmsisnn}. MCUNet's TinyEngine generates model-specific code and plans memory using the network topology~\cite{lin2020mcunet}; DORY formulates memory tiling as a constraint-programming problem~\cite{burrello2021dory}. Heterogeneous deployment is also established: Vela compiles supported subgraphs for Ethos-U NPUs while leaving unsupported operations for CPU execution~\cite{arm_vela}, and MATCH builds on TVM~\cite{chen2018tvm} to select hardware execution modules and schedules using extensible latency or energy cost models~\cite{hamdi2025match}.

Measured costs and application-level accuracy requirements also have precedents. nn-Meter predicts inference latency from kernel-level measurements while accounting for runtime operator fusion~\cite{zhang2021nnmeter}. ApproxTuner selects approximations for tensor computations under end-to-end quality requirements~\cite{sharif2021approxtuner}. Low-precision accumulation has also been studied for quantised networks: WrapNet adapts networks to 8-bit accumulators~\cite{ni2020wrapnet}, and A2Q trains weights so that every sum fits a given accumulator width~\cite{colbert2023a2q}. Our compiler brings measured costs and an accuracy tolerance to a new execution target, the drawing operations of MCU GEs, whose 8-bit accumulators it handles without retraining, and accounts for the CPU work and coordination they need.

%% file: sections/system.tex
\section{System Design}
\label{sec:system}

\begin{table}[t]
\caption{Graphics engines found in our survey of MCUs, grouped by tier, with the MCU families that carry them.}
\label{tab:tiers}
\footnotesize\setlength{\tabcolsep}{1.5pt}
\begin{tabularx}{\columnwidth}{@{}ll>{\raggedright\arraybackslash}X@{}}
\toprule
Tier & GE (designer) & MCUs \\
\midrule
\multirow{4}{*}{\shortstack[l]{I\\Blitter}}
 & DMA2D (ST) & STM32$^{*}$ F4, H7, L4+, U5, N6~\cite{st_stm32f4f7_dma2d,st_dma2d} \\
 & 2D GPU (Microchip) & Microchip PIC32MZ DA~\cite{microchip_pic32mzda_ds} \\
 & IPA (GigaDevice) & GigaDevice GD32H7~\cite{gigadevice_gd32h7} \\
 & 2D DMA$^{a}$ (Bouffalo) & Bouffalo BL808~\cite{bouffalo_bl808} \\
\midrule
\multirow{3}{*}{\shortstack[l]{II\\Pixel\\pipeline}}
 & PXP (NXP) & NXP i.MX RT series$^{*}$~\cite{nxp_rt1050,nxp_rt1170} \\
 & {PPA} (Espressif) & Espressif ESP32-P4, S31~\cite{espressif2025esp32p4trm,espressif2026esp32s31ds} \\
 & GE2D (Sony) & Sony CXD5602~\cite{sony_cxd5602} \\
\midrule
\multirow{7}{*}{\shortstack[l]{III\\2D GPU}}
 & {NEMA$|$pico} (Think Silicon) & Ambiq Apollo 4, 5~\cite{apollo4plus_ds,ambiq_apollo510_ds} \\
 & {D/AVE 2D} (TES) & Renesas RA6, RA8, RX~\cite{renesas_ra_drw,renesas2025ra8p1um,renesas_rx_drw2d} \\
 & & Alif Ensemble~\cite{alif_e3_ds,alif_e7_ds,alif_e8} \\
 & VGLite (VeriSilicon) & NXP i.MX RT series$^{*}$~\cite{nxp_vglite_rm,nxp_rt500,nxp_rt700} \\
 & & Infineon PSoC Edge~\cite{infineon_psocedge_gfx} \\
 & NeoChrom (ST) & STM32$^{*}$ U5, H7R/S, N6~\cite{st_stm32u5g9_ds,st_stm32h7s7_ds,st_stm32n6_ds} \\
 & 2D graphics core (Infineon) & Infineon TRAVEO T2G~\cite{infineon_traveo_t2g} \\
\bottomrule
\end{tabularx}\\[2pt]
\raggedright\scriptsize $^{a}$Copies, rotates and fills, but cannot blend. $^{*}$Some boards carry two GEs, a GPU next to a blitter or pixel pipeline.
\vspace{-3mm}
\end{table}

Our system has two components: an MCU with a GE, and a compiler (Figure~\ref{fig:workflow}). We first profile each GE once and build its cost model (\S\ref{sec:profiling}). The compiler builds the core layers of neural networks from the GE's drawing operations (\S\ref{sec:layers}) and, for a given objective, generates a plan that splits the model between the CPU and the GEs, deciding which processor runs each layer, where each layer's data is stored and how deeply the CPU sleeps (\S\ref{sec:compiler}). The MCU then runs the plan.

\subsection{Graphics Engines on MCUs}
\label{sec:background}

As \S\ref{sec:intro} notes, an MCU's GE is used primarily to draw visual changes on a display and is idle most of the time, but vendors do not document the properties needed to use it for computation. To our knowledge, no prior work has characterised MCU GEs as compute engines.

We surveyed MCUs and identified at least 27 with a GE, as shown in Table~\ref{tab:tiers}. They vary in architecture and capabilities. Hence, we group them into three tiers of increasing capability: (I) blitters (block image transfer engines), (II) pixel pipelines, and (III) 2D GPUs. Blitters copy and fill rectangles, convert pixel formats and blend images. Pixel pipelines can stream an image through a fixed chain of stages that can scale, rotate, and recolour it. 2D GPUs can run lists of drawing commands, sample images with interpolation while transforming them, and combine them with programmable blending. All three tiers can read images from memory, process them, and write the results back.

\begin{figure}[t]
  \centering
  \includegraphics[width=0.8\columnwidth]{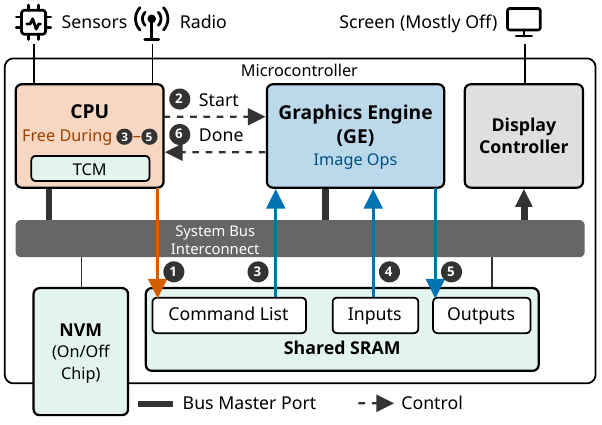}
  \vspace{-3mm}
  \caption{Typical architecture of an MCU with a graphics engine (GE). The CPU and the GE share the bus and SRAM, while the GE reaches the CPU's tightly coupled memory (TCM) slowly or not at all. The CPU writes a command list (1) and starts the GE (2). The GE fetches the list, reads its inputs, writes its results (3--5) and raises an interrupt (6). Meanwhile, the CPU can sense, compute or sleep.}
  \label{fig:arch}
  \vspace{-6mm}
\end{figure}

Our survey focuses on graphics blocks that read image data from memory, process it, and write the result back. We exclude display controllers and camera interfaces whose main role is moving pixels between memory and an external device, even if they offer some image processing. MCUs may also include DSPs and NPUs, which are explored extensively for signal processing and ML inference~\cite{moss2022max78000,millar2025unpu}. Our focus is on repurposing hardware designed for drawing.

\subsection{Characterising Graphics Engines}
\label{sec:profiling}

\begin{table}[t]
  \caption{Properties of the five GEs we profile on four MCUs. CPU and GE run at 96\,MHz (90\,MHz on the ESP32). MAC: one multiply-accumulate per colour channel on the GE; on the CPU, the SIMD kernels of CMSIS-NN (ESP-NN on the ESP32). Energy is measured above the power of the CPU waiting in WFI.}
  \label{tab:ge}
  \footnotesize
  \def\s#1{\begin{tabular}[c]{@{}c@{}}#1\end{tabular}}%
  \setlength{\tabcolsep}{0.5pt}
  \begin{tabular*}{\columnwidth}{@{\extracolsep{\fill}}lccccc@{}}
    \toprule
     & \textbf{Apollo4} & \textbf{RA8P1} & \textbf{ESP32-P4} & \textbf{\s{STM32-\\NC}} & \textbf{\s{STM32-\\D2D}} \\
    \midrule
    CPU (Cortex) & M4F & M85 & RISC-V & M55 & M55 \\
    GE & \s{NEMA\\pico} & \s{D/AVE\\2D} & PPA & \s{Neo-\\Chrom} & DMA2D \\
    GE tier & III & III & II & III & I \\
    \midrule
    \multicolumn{6}{@{}l}{\textbf{Clock and control}} \\
    Max clock, CPU/GE (MHz) & 192/96\textsuperscript{b} & 1000/250 & 360/180 & 800/400 & 800/200 \\
    Commands per call & list & list & one & list & one \\
    Overhead, GE/CPU (\textmu s) & 7--8/1--6 & 3/92 & n/a/12--17 & 1.4/240 & 1.4/229 \\
    MMAC/s, GE/CPU & 371/10 & 102/39 & 81/12 & 144/29 & 121/29 \\
    MAC speed-up, GE/CPU & 36$\times$ & 2.6$\times$ & 6.8$\times$ & 5.0$\times$ & 4.2$\times$ \\
    \midrule
    \multicolumn{6}{@{}l}{\textbf{Memory}} \\
    SRAM (MB)/TCM (KB) & 2.4/384 & 1.6/256 & 0.75/8 & \multicolumn{2}{c}{4.1/192} \\
    NVM/off-chip (MB)\textsuperscript{c} & 2/-- & 1/64+64 & --/32+16 & \multicolumn{2}{c}{--/64} \\
    GE reaches TCM & $\checkmark$ & $\times$ & $\times$ & $\times$ & $\times$ \\
    Shared-SRAM slowdown & 59\% & 42--56\% & n/a & 9.5\% & 1.6\% \\
    \midrule
    \multicolumn{6}{@{}l}{\textbf{Power}} \\
    GE busy/idle (mW) & 14.7/2.2 & 15.3/1.3 & 23.1/9.0 & 8.6/1.2 & 5.4/0.9 \\
    MAC energy saving, GE/CPU & 5.4$\times$ & 2.6$\times$ & 10.7$\times$ & 4.0$\times$ & 5.6$\times$ \\
    GE off$\rightarrow$on (\textmu s) & 43 & 300 & 43 & 0.2 & n/a \\
    CPU deep sleep\textsuperscript{a} & $\checkmark$ & $\checkmark$ & $\times$ & $\times$ & $\times$ \\
    \bottomrule
  \end{tabular*}\\[2pt]
  \raggedright\scriptsize \textsuperscript{a}Sleep deeper than WFI while the GE runs. \textsuperscript{b}GE clock fixed. \textsuperscript{c}On-chip MRAM / board memory: SDRAM + flash (RA8P1), in-package PSRAM + flash (ESP32), flash (STM32).
\vspace{-3mm}
\end{table}

We measure the performance, power consumption and memory access of five GEs from four vendors, which together span all three tiers (\S\ref{sec:background}). Two are 2D GPUs: the NEMA pico of the Ambiq Apollo4 Plus~\cite{apollo4plus_ds} and the D/AVE 2D of the Renesas RA8P1~\cite{renesas2025ra8p1um}. The third is a pixel pipeline, the pixel-processing accelerator (PPA)~\cite{espressif2026idfppa} of the Espressif ESP32-P4~\cite{espressif2025esp32p4trm}. The STMicroelectronics STM32N6~\cite{st_stm32n6_ds} has two GEs, a NeoChrom 2D GPU and a DMA2D blitter, which we study separately as STM32-NC and STM32-D2D. We call the other three chips the Apollo4, the RA8P1 and the ESP32, and each of their engines the chip's GE. Table~\ref{tab:ge} summarises the CPUs, the GEs and our measurements.

We time each GE operation with a hardware counter on the same chip and check its outputs against a reference implementation on the CPU. To measure power, we record one capture with the GE switched off, switched on but idle, and running the operation, while the CPU waits in WFI. The differences between these phases give the GE's idle power and the additional power of the operation.

These measurements lead to three findings. First, a GE runs in its own clock domain, and every call to it has a fixed submission overhead. Second, the GE and the CPU can slow each other down, mainly when they access the same SRAM region. Third, a GE saves energy in two ways: it runs certain operations more efficiently than the CPU, and the CPU can sleep while the GE runs, although how deeply depends on the chip. The numerical behaviour of the GEs varies by operation, so we describe it with each operation in \S\ref{sec:layers}.

\fakepar{Clock and Control} Like the CPU, the GE is a bus master (Figure~\ref{fig:arch}). The CPU writes a list of drawing commands, called a \emph{command list}, into shared memory and starts the GE, which then runs on its own and raises an interrupt when the list is finished. Meanwhile, the CPU is free to do other work or to sleep, but it can compete with the GE and the display controller for memory (see Memory). The GE runs in its own clock domain: at a fixed 96\,MHz on the Apollo4, and on the other chips from a bus clock of at most half the CPU's maximum (Table~\ref{tab:ge}; Appendix~\ref{app:clocks}).

Every call to a GE has a fixed submission overhead, in addition to a per-pixel cost that grows with the number of pixels the call processes (Table~\ref{tab:ge}). Once started, a GE is fast at the operations it supports: a blending operation computes one multiply-accumulate per colour channel (\S\ref{sec:layers}), 2.6 to 36 times faster and with 2.6 to 10.7 times less energy than the SIMD kernels of CMSIS-NN or ESP-NN on the same chip (Appendix~\ref{app:ops} compares all operations), although the ESP32's GE and STM32-D2D only approximate the sum with alpha blends (\S\ref{sec:precision}). In a model layer, however, data must also be prepared for the GE, and every call pays the overhead. The overhead has two parts with different effects. The GE's start-up delays its computation and adds latency, whereas the CPU's work to issue the call, mostly keeping the data cache coherent with the GE's memory on the RA8P1 and STM32, keeps the CPU busy and awake.

Simpler GEs, such as the ESP32's and STM32-D2D, accept one command at a time, so the CPU starts each command and pays the overhead for each; we treat them as GEs with a command list of size one. We use only the GEs' built-in drawing operations, not custom programs, so that our approach generalises to other GEs. The NEMA core of the Apollo4's GE and STM32-NC also has a programmable fragment-shader core, but its instruction set is undocumented and the other GEs have none, so we leave it to future work.

\fakepar{Memory} The GEs access the shared SRAM like the CPU and the display controller, so the GE and the CPU can slow each other down when they access the same SRAM region at the same time. In a shared region, the GE slows down by 2 to 59\%, depending on the GE, but by less than 0.5\% in a separate region, so careful data placement removes almost all of this interference. Some MCUs also have a small memory between the CPU and the interconnect: tightly coupled memory (TCM) on the Apollo4, RA8P1 and STM32, and a scratchpad on the ESP32. The CPU accesses it faster than shared SRAM, but the GE accesses it more slowly (Apollo4) or not at all (RA8P1 and STM32).

\fakepar{Power} While computing, a GE adds about 5 to 23\,mW relative to having it switched off, and when enabled but idle, it still adds about 1 to 9\,mW (Table~\ref{tab:ge}). All these chips can avoid the idle power by powering the GE down or stopping its clock, but switching it back on takes between 0.2\,\textmu s and 300\,\textmu s, depending on the chip and on whether the GE keeps its state. Switching the GE off therefore saves energy only if the idle interval outweighs the energy of shutdown and restart. For the Apollo4, we estimate this break-even interval at about 0.1\,ms from the CPU energy spent on the transitions, excluding any energy the GE draws during power-up.

We also determine which CPU sleep states let the GE keep running. The Apollo4 and RA8P1 CPUs can enter deep sleep, whereas the ESP32 and STM32 CPUs can only wait for interrupts, and on the STM32 only if the sleep configuration keeps the GE's clocks running. Deeper modes, such as the RA8P1's Software Standby and the ESP32's light sleep, stop the GE before its command list completes.

Together, these findings set the conditions under which a GE can take work from the CPU: a call must be large enough to hide its submission overhead, the GE's and the CPU's data should sit in different memory regions, and the CPU's sleep state must suit the chip. \S\ref{sec:compiler} uses these conditions to decide which layers to run on the GE, where to place their data and how deeply the CPU sleeps.

%% file: sections/layers.tex
\section{Drawing Operations for Deep Learning}
\label{sec:layers}

The characterisation in \S\ref{sec:profiling} shows that GEs can execute some operations faster and with less energy than the CPU. We now examine which drawing operations they support (\S\ref{sec:imageops}), how these operations map to DL layers (\S\ref{sec:mappings}), and how their arithmetic affects the results (\S\ref{sec:precision}).

\subsection{Supported Drawing Operations}
\label{sec:imageops}

\fakepar{The Graphics Pipeline} Although GEs vary across vendors, their image-processing flow has three main steps: reading and transforming source pixels, blending them with destination pixels, and writing the results to memory. We describe the parts of this flow that our mappings use.

For an operation on an image, the GE reads a \emph{source} image from memory. Depending on its capabilities, it can convert the colour format, scale the image or apply a \emph{colour lookup table}, replacing each 8-bit value $v$ with entry $v$ of a 256-entry table. Blending then combines each source pixel $S$ with the pixel $D$ at the corresponding position in a \emph{destination} image and writes the result $F$ back:
\begin{equation}
  \label{eq:blend}
  F = \min\bigl(1,\ S \cdot S_f + D \cdot D_f\bigr).
\end{equation}
Colour values are normalised to $[0,1]$: the GE stores each value $v$ as an 8-bit integer $255v$, so 0 is stored as 0 and 1 as 255, and the equation applies independently to each colour channel. The \emph{blend factors} $S_f$ and $D_f$ determine the computation. Depending on the engine, the factors they support can be zero, one, a constant colour $C$, source or destination colour or alpha values, and their complements. A fill writes a constant colour without reading a source image.

\begin{table}[t]
  \caption{Drawing operations supported by the five GEs, their computations, and their uses in deep learning. Colour values are normalised to $[0,1]$ and results are clamped to this range; colour lookup instead uses an 8-bit integer index. $\checkmark$: supported; $\circ$: partially supported; $\times$: unsupported. \textsuperscript{a}A constant multiply while reading the source, followed by an additive blend.}
  \label{tab:ops}
  \footnotesize
  \setlength{\tabcolsep}{1.6pt}
  \begin{tabular}{@{}llcccccl@{}}
    \toprule
    Drawing operation & Computes
      & \rotatebox{90}{Apollo4}
      & \rotatebox{90}{RA8P1}
      & \rotatebox{90}{ESP32}
      & \rotatebox{90}{STM32-NC}
      & \rotatebox{90}{STM32-D2D}
      & DL use \\
    \midrule
    Copy & $F=S$
      & $\checkmark$ & $\checkmark$ & $\checkmark$ & $\checkmark$ & $\checkmark$
      & \begin{tabular}[t]{@{}l@{}}Crop,\\ splitting\end{tabular} \\
    Fill & $F=C$
      & $\checkmark$ & $\checkmark$ & $\checkmark$ & $\checkmark$ & $\checkmark$
      & Padding \\
    \begin{tabular}[t]{@{}l@{}}Constant-colour\\ blend\end{tabular}
      & $F=D+C\cdot S$
      & $\checkmark$ & $\checkmark$\textsuperscript{a} & $\times$ & $\checkmark$ & $\times$
      & Convolution \\
    Additive blend & $F=D+S$
      & $\checkmark$ & $\checkmark$ & $\times$ & $\checkmark$ & $\times$
      & Elem.\ sum \\
    \begin{tabular}[t]{@{}l@{}}Saturating\\ subtraction\end{tabular}
      & $F=\max(0,S-D)$
      & $\checkmark$ & $\checkmark$ & $\times$ & $\checkmark$ & $\times$
      & Max pooling \\
    Modulation & $F=D\cdot S$
      & $\checkmark$ & $\times$ & $\times$ & $\checkmark$ & $\circ$
      & Elem.\ product \\
    Alpha blending & $F=\alpha S+(1-\alpha)D$
      & $\checkmark$ & $\circ$ & $\checkmark$ & $\checkmark$ & $\checkmark$
      & Approx.\ conv. \\
    Colour lookup & $F=T[S]$
      & $\checkmark$ & $\checkmark$ & $\checkmark$ & $\checkmark$ & $\circ$
      & Activations \\
    Point sampling & nearest pixel
      & $\checkmark$ & $\checkmark$ & $\times$ & $\checkmark$ & $\times$
      & Resize (nearest) \\
    Bilinear filtering & weighted mean
      & $\checkmark$ & $\checkmark$ & $\checkmark$ & $\checkmark$ & $\times$
      & \begin{tabular}[t]{@{}l@{}}Avg.\ pool,\\ resize\end{tabular} \\
    \bottomrule
  \end{tabular}
\vspace{-3mm}
\end{table}

\fakepar{Operations from the Blend Equation} Different choices of the blend factors in Equation~\ref{eq:blend} give different computations. Setting $S_f=1$ and $D_f=0$ copies the source, while setting both factors to one adds the two images. Setting $S_f=C$ and $D_f=1$ multiplies the source by a constant and adds it to the destination, performing a multiply-accumulate at every pixel. Setting $S_f=D$ and $D_f=0$ multiplies two images pixel by pixel, an operation called \emph{modulation}. \emph{Alpha blending} uses $S_f=\alpha$ and $D_f=1-\alpha$ to compute a weighted average.

The engines differ in which of these computations they support (Table~\ref{tab:ops}). All three tier III GEs can multiply an image by a constant colour and add it to the destination, and they can add two images. The Apollo4 and STM32-NC set $S_f = C$. The RA8P1 cannot, so it multiplies the source by $C$ while reading it and then adds it with an additive blend. The tier I and II GEs of the ESP32 and STM32-D2D cannot multiply by a constant colour, but they support alpha blending. 

\begin{figure*}[t]
  \centering
  \includegraphics[width=\textwidth]{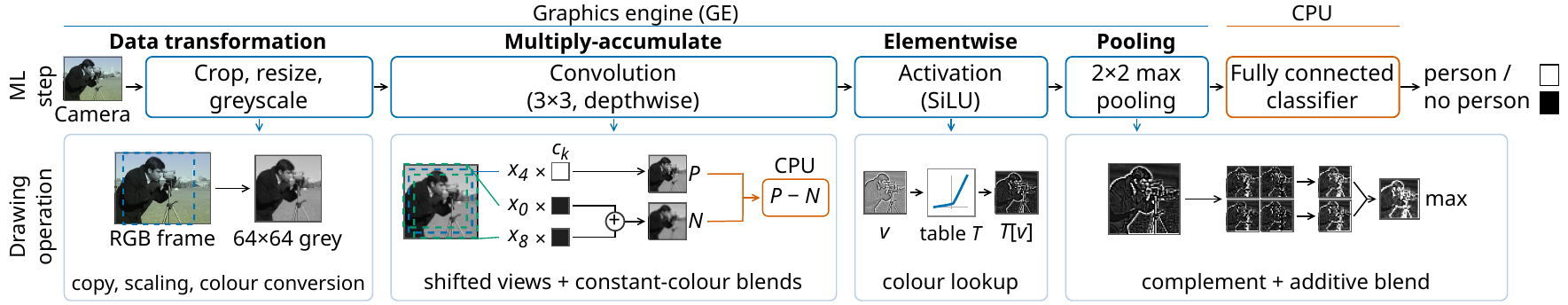}
  \vspace{-3mm}
  \caption{A simplified person-detection pipeline mapped to drawing operations. A $3\times3$ depthwise convolution reads nine shifted views $x_k$ of the padded input, the input read at each of the nine filter offsets. Each view is blended with a constant colour $c_k$ representing the scaled weight magnitude into $P$ for positive weights or $N$ for negative weights. The CPU subtracts the accumulators and requantises the result. A colour lookup applies the activation, and pairwise maxima over four shifted views produce the max-pooled output.}
  \label{fig:ops}
  \vspace{-4mm}
\end{figure*}

\subsection{Layer Mappings}
\label{sec:mappings}

We group the operations of DL models that process audio, motion and camera data~\cite{zhang2017helloedge,monjur2023soundsieve,anguita2013har,saha2022tinyodom,lin2020mcunet,moss2022max78000} into four stages, in the order in which they typically occur: data transformation, multiply-accumulate layers, elementwise operations and pooling. Each stage maps to one or more drawing operations (Table~\ref{tab:ops}). Figure~\ref{fig:ops} illustrates these mappings for a camera pipeline that detects people in a video stream.

\fakepar{Tensors as Images} Before mapping these stages, we represent tensors as images. The layers of a DL model exchange data as tensors, which are arrays of values indexed by position and channel. To process these arrays on a GE, we represent each spatial or sample position as a pixel and each channel value as an 8-bit colour value. A channel can occupy a separate greyscale image, or four channels can be packed into one RGBA image for the GE to process together. For signed 8-bit tensors, we add 128 to place values in the unsigned pixel range. The zero point shifts by the same amount, and the bias or the lookup table absorbs the offset.

\fakepar{Data Transformation} Data transformation prepares input (sensor) data for a model by changing its dimensions, layout or colour representation. A copy crops a camera frame, a fill writes padding, scaling resizes the frame, and supported colour conversions can turn it into greyscale.

\fakepar{Multiply-Accumulate Layers} Layers such as convolutions and fully connected layers compute weighted sums of input values. In a convolution, each output combines input values from a local region, using the filter weights. For a weight $w_k$, where $k$ indexes the filter positions and input channels, let $(i,j)$ be the weight's offset within the filter and $m$ the input channel it multiplies. The \emph{shifted view} $x_k$ is input channel $m$ read at offset $(i,j)$. At unit stride, the GE reads each view in place, starting from a shifted source address, so the input is never copied. For padding, we store the input with a border of zero-point values, so views at the edges read zeros. For a stride $s$, we split the input into $s \times s$ sub-images of every $s$-th pixel, and each view reads one sub-image at unit stride.

A constant-colour blend multiplies $x_k$ by an 8-bit constant $c_k$ and adds the result to the destination at every output position, so an output channel with $K$ nonzero weights requires $K$ blends. Because $c_k$ is unsigned, it holds the weight magnitude $|w_k|$, scaled into the 8-bit range (\S\ref{sec:precision}), and we accumulate the contributions of positive and negative weights in separate images, $P$ and $N$, both initially zero. Early desktop graphics hardware used the same approach for signed filters~\cite{hopf1999conv,larsen2001matmul}. At each output position,
\begin{equation}
  \label{eq:pn}
  P = \min\Bigl(255, \sum_{k:\,w_k>0} b_k\Bigr),\qquad
  N = \min\Bigl(255, \sum_{k:\,w_k<0} b_k\Bigr),
\end{equation}
where $b_k \approx x_k c_k / 255$ is the contribution of one blend: because colour values are normalised to $[0,1]$, the GE multiplies $x_k$ by $c_k/255$ and drops the fractional part. The exact rounding rule differs slightly between engines. The CPU then subtracts $N$ from $P$, applies the bias and zero-point correction, and requantises to the layer's output scale~\cite{jacob2018quantization}. The ESP32 and STM32-D2D, which lack a constant-colour blend, approximate the weighted sums with chains of alpha blends instead (Appendix~\ref{app:approx_alpha_blend}). Because $P$ and $N$ are 8-bit images, this mapping suits layers with few products per output, such as depthwise convolutions (\S\ref{sec:precision}).

\fakepar{Elementwise Operations} Elementwise operations compute each output from one or more input values at the same position. They include activations, addition and multiplication. An activation maps each input value to an output value. For an 8-bit input and output, a 256-entry colour lookup can reproduce this mapping exactly. This covers quantised activations such as sigmoid, ReLU and SiLU. An additive blend gives the exact sum of two tensors when both inputs and the output use the same scale and a zero point of 0, as ReLU outputs often do; otherwise, the CPU first rescales the inputs. Modulation multiplies two tensors pixel by pixel, for example an audio frame by a window function.

\fakepar{Pooling} Pooling reduces each local window of values to a single value, usually its average or maximum, to produce a smaller output. Average pooling over $2\times2$ windows with stride 2 maps to bilinear downscaling by a factor of two along each axis, with sampling positions at the window centres. The ESP32 GE computes the exact average with the CPU's rounding. The RA8P1 averages one axis at a time and rounds down after each, so it is at most one step below the CPU result. The Apollo4 and STM32-NC weight neighbouring pixels by $7/16$ and $9/16$ instead of $1/2$, so their error depends on the data. On the layer outputs of our evaluation models (\S\ref{sec:eval}), 99\% of outputs are within six steps of the CPU result.

Max pooling takes the largest value in each window. No drawing operation computes a maximum, but we can build one from a saturating subtraction, $u \ominus v = \max(0, u-v)$, since $\max(u,v) = v + (u \ominus v)$. The GE computes $u \ominus v$ by complementing $u$, adding $v$ with an additive blend, and complementing the result. As in convolution, the GE reads one shifted view of the input per window position and takes pairwise maxima over these views.

\subsection{Limitations}
\label{sec:precision}

Unlike the CPU, which accumulates in 32 bits, the GEs round and saturate every intermediate result to 8 bits, so some results differ from the CPU's. An error in one layer propagates to later layers and can change the model's output, so the compiler must know where these differences arise. Copying, padding, colour lookups and max pooling reproduce the CPU results exactly, and so does addition under the conditions in \S\ref{sec:mappings}. Average pooling differs by a few steps (\S\ref{sec:mappings}). Multiply-accumulate layers can differ more, because each product is rounded and each accumulator saturates at 255.

\fakepar{Rounding} Each blend drops the fractional part of its product, so on random inputs it loses half a step on average. These losses all have the same sign, so the error of a sum grows linearly with the number of products $K$. The alpha-blend chains of the ESP32 and STM32-D2D lose more precision, because they store a weighted average in 8 bits that the CPU scales up, and round the $\alpha$ of each blend to 8 bits. The bias can remove the predictable part of this loss (Appendix~\ref{app:rounding}).

\fakepar{Overflow} Each blend clamps its result to the colour range, which is 255 for 8-bit values (Equation~\ref{eq:blend}). If either accumulator saturates, information is lost before the CPU computes $P-N$. The scale at which the weight magnitudes become the constants $c_k$ sets a trade-off: larger constants give finer weights but fill the accumulators faster. We choose this scale for each output channel (Appendix~\ref{app:rounding}).

Both errors grow with the number of products per output, so pointwise convolutions and fully connected layers, which often sum hundreds of products, stay on the CPU. In the evaluated models (\S\ref{sec:eval}), the layers that run on the GE sum at most 49 products, with a median of 9. Their RMS output error is about one to two steps for the tier III GEs and two to twelve steps for the alpha-blend chains (Appendix~\ref{app:rounding}). A layer therefore runs on the GE either exactly or with a numerical error checked on calibration data, or remains on the CPU. The compiler (\S\ref{sec:compiler}) selects among these options.

%% file: sections/compiler.tex
\section{Compiler}
\label{sec:compiler}

The previous sections show that GEs can run the core layers of DL models faster and with less energy than the CPU. Whether offloading a layer helps, however, depends on the layer and the board: converting data and submitting commands add CPU work, switching the GE on and off costs time and energy, and the GE's arithmetic can change the outputs (\S\ref{sec:profiling}, \S\ref{sec:precision}). We therefore design a compiler that decides ahead of time how to split each model between the CPU and the GEs (Figure~\ref{fig:workflow}). It takes an INT8 model, a board description listing the GE's drawing operations, their rounding and saturation, and their measured time and power, the input period, an accuracy mode and calibration inputs, which are sample inputs supplied with the model. The input period is the time between two consecutive inputs, for example 33\,ms for a camera at 30\,fps. It minimises one of three objectives: latency per inference, for responsive applications; energy over one input period, for battery-powered devices; or CPU busy time per inference, which leaves the CPU free for other tasks. CPU-only execution with CMSIS-NN~\cite{lai2018cmsisnn} or ESP-NN~\cite{espressif2026espnn} on the ESP32 serves as both the baseline and the fallback, so compilation requires a CPU-only plan that fits in memory and meets the input period.

\subsection{Plan Space and Cost Model}
\label{sec:offload}
\label{sec:cost}

A plan chooses a \emph{variant} for each layer: the CPU kernel, or a sequence of GE steps built from the mappings of \S\ref{sec:mappings}, including the CPU steps that convert between tensors and images. GE variants must use supported drawing operations and meet the limits of \S\ref{sec:precision}. The plan also places each buffer in TCM or shared SRAM, decides when to power off the GE and the memory banks that hold no live data, and determines how deeply the CPU sleeps. The compiler can tile a GE layer by output rows, so that the CPU converts the previous and next tiles while the GE computes one~\cite{burrello2021dory}. We tile only on GEs with command lists, whose commands the generated code records once and replays for every input; on the other GEs, the CPU is busy submitting each command.

Following profile-based cost models~\cite{hamdi2025match,zhang2021nnmeter}, we profile each board once and predict a plan's time, energy, and CPU busy time from the measured steps, scaling the nearest measurement by the amount of work. Besides the steps themselves, the model includes the GE-specific costs of \S\ref{sec:profiling}: command submission, tensor-image conversions, the slowdown when the CPU and the GE share an SRAM region, GE power transitions and CPU wake-up. Energy covers the full input period, including the wait for the next input.

\subsection{Accuracy-Bounded Planning}
\label{sec:split}
\label{sec:problem}

Choices for different layers affect each other: neighbouring GE layers can keep data as images and avoid an intermediate conversion, all layers compete for memory, and whether powering off the GE pays off depends on the surrounding steps. We therefore choose all variants, placements and power states together with a mixed-integer linear program (MILP), as POET does for training schedules on edge devices~\cite{patil2022poet}. It admits only plans that fit in memory, are predicted to finish within the input period, and perform no worse than CPU-only execution on the selected objective.

The compiler offers two accuracy modes. \emph{Exact mode} allows only variants that reproduce the CPU's outputs. \emph{Bounded mode} also allows approximate variants if the whole model stays within a tolerance of CPU-only execution on the calibration inputs, taken from the dataset or, if none are available, generated at random. For classifiers, the default tolerance is a 1-percentage-point loss in accuracy on labelled inputs; without labels, at least 99\% of predictions must agree with CPU-only execution. Random inputs only check numerical consistency and do not establish accuracy on application data. The compiler also checks each candidate plan by simulating it on these inputs, here with the GE's exact integer arithmetic~\cite{sharif2021approxtuner}. Errors from different approximate layers can cancel, so a plan that fails excludes only its combination of approximate variants, while other combinations with fewer or more approximate layers remain allowed. Starting from the exact-mode plan, the MILP repeatedly proposes the cheapest plan that is not excluded, and the compiler keeps each plan that passes the check, until no cheaper plan remains or a set number of tries is reached (Appendix~\ref{app:search}). For our models, 20 tries find the same plans as a 200-try search.

%% file: sections/eval.tex
\section{Evaluation}
\label{sec:eval}

We evaluate the compiler across four MCUs to answer three questions. First, how much does GE offloading improve inference latency, energy efficiency, and CPU headroom while preserving model accuracy (\S\ref{sec:eval:e2e})? Second, which compiler techniques drive these gains, and why do simpler placement heuristics fall short (\S\ref{sec:eval:ablation})? Third, can the GE execute inference alongside active display rendering (\S\ref{sec:eval:cpu})? We conclude with a smart-glasses case study showing the GE operating alongside an NPU (\S\ref{sec:usecase}).

\subsection{Experimental Setup}

\begin{figure}[t]
  \centering
  \includegraphics[width=0.8\columnwidth]{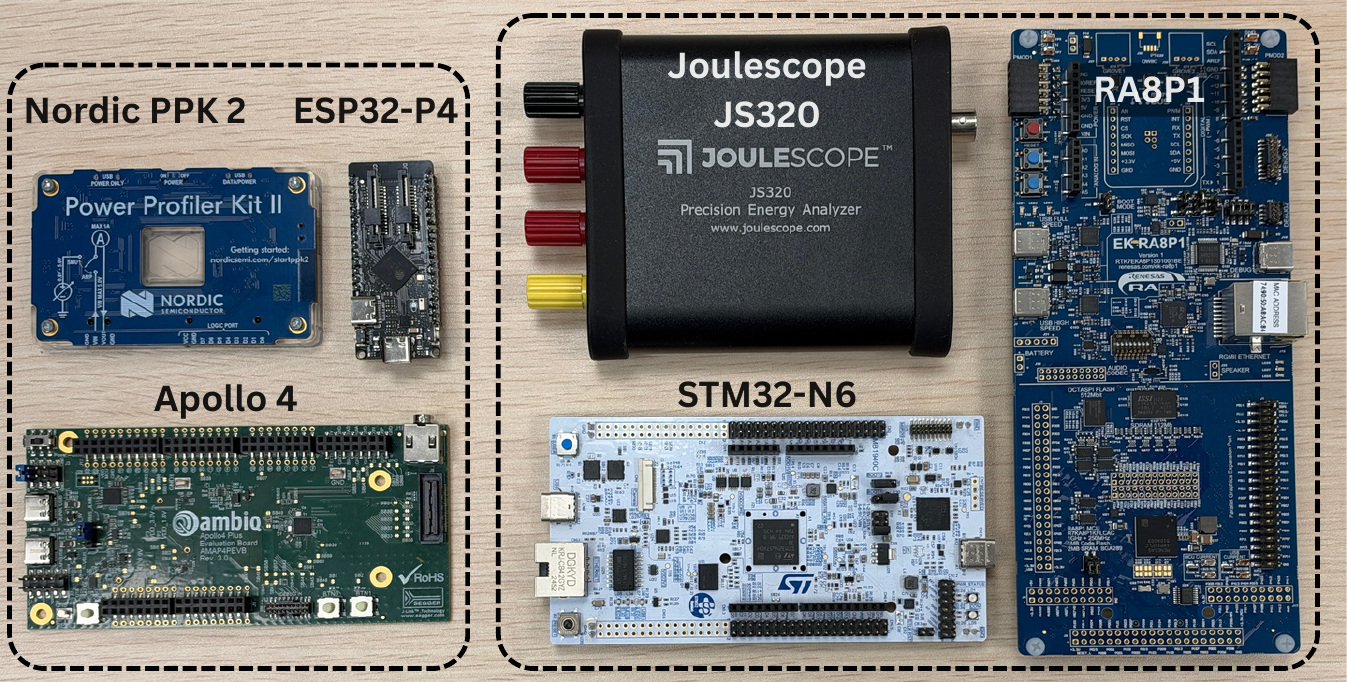}
  \vspace{-3mm}
  \caption{The four boards we evaluate: the Ambiq Apollo4 Plus EVB, the ESP32-P4 on a FireBeetle~2, the Renesas EK-RA8P1 and the ST NUCLEO-N657X0-Q (STM32), with the two energy meters, a Nordic Power Profiler Kit II and a Joulescope JS320.}
  \label{fig:boards}
  \vspace{-4mm}
\end{figure}

\fakepar{Boards} We use the five GEs of the four MCUs of \S\ref{sec:profiling} (Figure~\ref{fig:boards}): the Apollo4 (Cortex-M4F), the RA8P1 (Cortex-M85), the ESP32 (RISC-V) and the STM32 (Cortex-M55). On the STM32, the compiler uses both GEs together and places each step on STM32-NC or STM32-D2D, so we report the chip as one entry. The CPU and the GEs run at 96\,MHz on all boards except the ESP32, which runs at 90\,MHz.

\fakepar{Models and Datasets} We evaluate eight INT8 models for camera, audio and motion sensing (Table~\ref{tab:models}). The three camera models that start from a raw frame (VWW, PD and Gaze) include their preprocessing (crop, resize and colour conversion). Gaze has the shape of TinyTracker~\cite{bonazzi2023tinytracker}, but with random weights, so we use it only for time and energy measurements. YOLOv5n does not fit in the RA8P1's on-chip memory. We compile every model in bounded mode, once for each objective (latency, energy and CPU busy time). We allow at most 1\,\% deviation from CPU-only execution for each model, measured as classifier accuracy, detection accuracy for YOLOv5n, and output spread for the gaze model. Additionally, the classifiers must also match at least 95\,\% of CPU-only predictions. Calibration inputs come from each model's dataset. Since the compiler tunes each plan to pass on its calibration set, we report accuracy on a separate test set from the same dataset, which the compiler never sees. All reported accuracies are measured.

\begin{table}[t]
  \caption{Evaluation models for camera, audio and motion sensing. MACs and weights: the model without its preprocessing.}
  \label{tab:models}
  \footnotesize
  \setlength{\tabcolsep}{2pt}
  \begin{tabular*}{\columnwidth}{@{\extracolsep{\fill}}llllrr@{}}
    \toprule
    \textbf{Model} & \textbf{Task} & \textbf{Data} & \textbf{Input} & \textbf{MACs} & \textbf{Weights} \\
    \midrule
    VWW~\cite{banbury2021mlperftiny} & person & COCO~\cite{lin2014coco} & 320$\times$240 RGB & 7.5\,M & 219\,KB \\
    PD~\cite{david2021tflm} & person & COCO & 320$\times$240 RGB & 7.2\,M & 219\,KB \\
    Gaze~\cite{bonazzi2023tinytracker} & gaze & -- & 160$\times$120 grey & 5.3\,M & 87\,KB \\
    YOLOv5n~\cite{jocher2020yolov5} & objects & COCO & 160$\times$160 RGB & 140\,M & 1.9\,MB \\
    MNIST & digits & MNIST~\cite{lecun1998mnist} & 28$\times$28 grey & 0.29\,M & 9.2\,KB \\
    \midrule
    YAMNet~\cite{google2020yamnet} & sounds & ESC-10~\cite{piczak2015esc} & 64$\times$96 log-mel & 24\,M & 139\,KB \\
    MiniResNet~\cite{st2025modelzoo} & sounds & ESC-10 & 64$\times$50 log-mel & 27\,M & 442\,KB \\
    \midrule
    HAR & activity & UCI-HAR~\cite{anguita2013har} & 128$\times$3 accel. & 0.06\,M & 4.0\,KB \\
    \bottomrule
  \end{tabular*}
\vspace{-3mm}
\end{table}

\fakepar{Baseline} The baseline is CPU-only execution of the same model, produced by the same compiler, with the optimised INT8 kernel library of each CPU: CMSIS-NN 6.0.0~\cite{lai2018cmsisnn} on the Apollo4, RA8P1 and STM32, and ESP-NN 1.5.0~\cite{espressif2026espnn} on the ESP32. Both libraries use the SIMD instructions of each CPU: the DSP extension of the Cortex-M4F, the Helium vector extension of the Cortex-M85 and Cortex-M55, and the PIE extension of the ESP32. To show what planning the whole model adds, we also compare with a MATCH-style baseline, which follows MATCH~\cite{hamdi2025match} in choosing each layer's processor from that layer's own predicted cost, and then moves the GE steps with the largest error back to the CPU until the plan meets the accuracy budget.

\fakepar{Measurement} Latency and CPU busy time are measured from a hardware counter (the CPU's cycle counter on the Apollo4, ESP32 and STM32, and a timer on the RA8P1). Energy is measured with a Power Profiler Kit II~\cite{nordic_ppk2} on the Apollo4 (1.8\,V chip supply) and the ESP32 (whole board, which has no separate chip rail), and with a Joulescope JS320~\cite{jetperch_js320} on the RA8P1 (3.3\,V MCU rail) and the STM32 (5\,V supply of the whole board). Each model runs inferences back to back. We alternate measurements between the baseline and the plan under test to cancel idle power drift. Each measurement is repeated at least five times. Results marked as predicted come from the cost model, whose mean absolute error against measurement is 1.0\,\% for latency, 2.8\,\% for energy and 1.5\,\% for CPU busy time (Appendix~\ref{app:predmeas}). Compiling a model takes seconds to minutes (Appendix~\ref{app:compile}).

\subsection{Overall Performance and Accuracy}
\label{sec:eval:e2e}

\begin{figure*}[t]
  \centering
  \includegraphics[width=\textwidth]{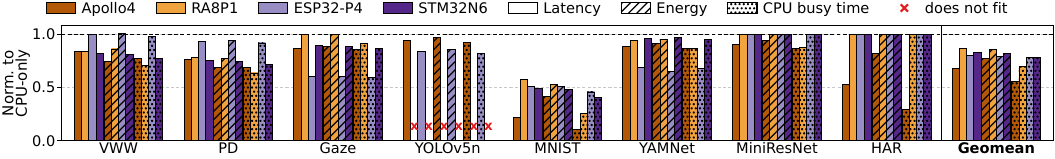}
  \vspace{-6mm}
  \caption{Measured latency and energy of each model's energy plan, and CPU busy time of its CPU-busy plan, on the four boards, normalised to CPU-only execution (lower is better). A bar at 1 means that the compiler keeps the CPU-only plan. Colour shows the board and hatching the metric, and Geomean is the geometric mean over the models of each board. A cross marks a model we did not run: YOLOv5n does not fit the RA8P1 and was not run on the STM32. On the ESP32, Gaze plans slightly exceed the output-error bound (1.05\,\% vs 1\,\% of output variance).}
  \label{fig:e2e}
  \vspace{-4mm}
\end{figure*}

\fakepar{Offloading to the GE accelerates inference across all four boards} Figure~\ref{fig:e2e} compares the compiler's plans against CPU-only execution across all four boards. Averaged across models, GE offloading speeds up inference by 1.16$\times$ to 1.47$\times$ and cuts energy by 1.17$\times$ to 1.30$\times$. Latency-optimal plans run at most about 6\,\% faster than energy-optimal plans on the Apollo4 and less than 1\,\% faster on the other boards (predicted), so Figure~\ref{fig:e2e} reports the latency of the energy-optimal plans. The Apollo4 sees the largest gains because its CPU has the slowest SIMD unit. On MNIST, where nearly every layer offloads to the GE, the Apollo4 runs 4.6$\times$ faster with 2.4$\times$ less energy. The STM32 includes two distinct GEs and most STM32 plans benefit from using both, mapping convolutions to the GPU and table lookups to the blitter, and run 1.21$\times$ faster on average. When offloading offers no benefit, such as on HAR (which the RA8P1, ESP32 and STM32 CPUs finish in under 3\,ms), the compiler retains the CPU-only plan. Across all benchmarks, no plan is slower than CPU-only execution, and the worst uses 0.4\,\% more energy.

\begin{figure}[t]
  \centering
  \includegraphics[width=\columnwidth]{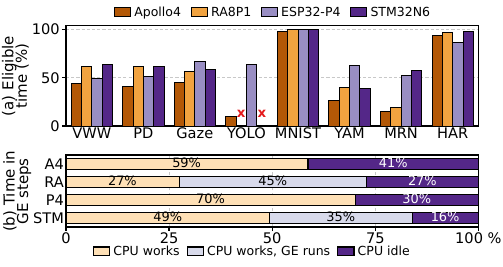}
  \vspace{-6mm}
  \caption{(a) Share of each model's CPU-only time spent in layers that the GE can run. A cross marks a model that does not fit the board. (b) How the time inside the GE steps of the energy plans is spent, summed over the models of each board. The CPU packs, submits and combines data on its own, does this work while the GE runs (row-band pipelining), or is idle while the GE runs. The split comes from the cost model, scaled to each step's measured time except on the STM32, where it is predicted.}
  \label{fig:time}
  \vspace{-4mm}
\end{figure}

\fakepar{End-to-end gains are bounded by two factors, the fraction of inference time that can run on the GE and the duty cycle} Figure~\ref{fig:time}a shows that GE-supported layers account for nearly all CPU-only runtime in MNIST and HAR, but only one-tenth to two-thirds in the six larger models, where pointwise convolutions remain on the CPU. Speedups closely track this offloaded share, ranging on the Apollo4 from 1.07$\times$ for YOLOv5n to 4.6$\times$ for MNIST. Energy savings also diminish as the board idles between inputs, since idle power is unaffected by GE offloading. At a 10\,\% duty cycle, the Apollo4 still reduces total energy by 16\,\% on average, whereas the RA8P1 and ESP32 see negligible savings due to their much higher idle power (predicted).

\fakepar{Offloading frees more CPU time than it saves in end-to-end latency} Because the CPU can sleep or service other tasks while the GE runs, plans targeting minimum CPU busy time reduce CPU active time by 1.28$\times$ to 1.80$\times$ on average across the four boards, and by nearly 10$\times$ for MNIST on the Apollo4 (Figure~\ref{fig:e2e}). The CPU is not idle throughout an entire GE step, however, since it must still prepare inputs, submit commands, and combine outputs. As Figure~\ref{fig:time}b shows, this host work occupies the CPU for 59\,\% to 84\,\% of GE-step time depending on the board, and only the RA8P1 and STM32 overlap a substantial fraction of it with GE execution. The rest is idle time available for other tasks or sleep.

\begin{figure*}[t]
  \centering
  \includegraphics[width=\textwidth]{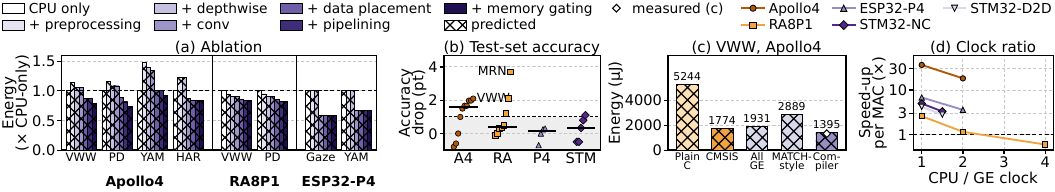}
  \vspace{-6mm}
  \caption{(a) Energy of the energy plan as each compiler technique is added, normalised to CPU-only execution (predicted). (b) Test-set accuracy drop of every plan in percentage points, with the median as a black bar and the 1-point budget that the compiler checks on calibration data as a grey band. (c) Energy per inference of VWW on the Apollo4 with the CPU libraries, two simpler placement methods and the compiler, all within the accuracy budget. The bars are predicted, and the diamond shows the measured energy of the compiler's plan. (d) Measured GE speed-up per multiply-accumulate over the optimised CPU library as the CPU clock rises relative to the GE clock, at every measured pair of clocks. Below the dashed line, the CPU is faster than the GE. Colour and marker show the board in (b) and (d).}
  \label{fig:panels}
  \vspace{-4mm}
\end{figure*}

\fakepar{A small accuracy budget unlocks most of the GE's speedup at minimal accuracy cost} Restricting the compiler to variants that reproduce CPU outputs exactly caps speedup at 1.04$\times$, whereas a budget of just 0.25 percentage points already captures most of the speedup achieved under the default 1-percentage-point budget (predicted). In practice, this relaxation costs little test accuracy, since across all plans evaluated on the unseen test set in Figure~\ref{fig:panels}b, the median drop is only 0.3 percentage points. Because the compiler enforces the budget on calibration data alone, some plans drop further on unseen inputs, up to 3.7 percentage points for MiniResNet on the RA8P1, from a plan that loses only 0.5 percentage points on calibration data.

\subsection{Compiler Ablation Study}
\label{sec:eval:ablation}
\label{sec:eval:ops}

\fakepar{GE offloading alone can increase energy without careful data placement and power management} Figure~\ref{fig:panels}a isolates each compiler technique by enabling them incrementally. On the Apollo4, GE offloading alone raises energy above CPU-only execution for VWW (1.05$\times$), PD (1.08$\times$), and YAMNet (1.35$\times$), because storing every tensor in shared memory forces slower CPU reads than from local memory. Adding data placement assigns each tensor to its processor's preferred memory, bringing all three models to or below CPU-only energy. Powering off unused memory banks further reduces VWW and PD to 0.79$\times$ and 0.74$\times$. On the RA8P1 and ESP32, GE offloading already saves energy on its own, and the later techniques contribute smaller gains. Turning the GE off between steps matters only on the Apollo4. Because its CPU draws so little power, leaving an idle GE powered on would increase energy on these models by roughly half, against under 2\,\% on the RA8P1 and ESP32 (\S\ref{sec:profiling}).

\fakepar{Whole-model planning outperforms per-layer placement} Figure~\ref{fig:panels}c compares the compiler against two simpler baselines for VWW on the Apollo4 under the same accuracy budget, one offloading every supported layer to the GE and the other assigning each layer from its standalone cost (as in MATCH). Both baselines consume more energy than CPU-only execution with CMSIS-NN because they evaluate layers in isolation, ignoring that each CPU--GE transition adds data-conversion overhead and keeps the GE powered on longer. By accounting for these cross-layer costs across the entire model, the compiler offloads only half as many layers to the GE and reduces energy by 1.34$\times$ over CMSIS-NN.

\fakepar{No fixed operator-to-processor mapping holds across boards} Even for depthwise convolutions, the operator class best suited to the GE and spanning 37 layers across our eight models, the GE outperforms the CPU on all 37 layers on the Apollo4 and nearly all on the RA8P1, but on only about half on the STM32 and a quarter on the ESP32 (predicted). Because the break-even point depends on both CPU throughput and per-call GE invocation overhead, each varying substantially across platforms (\S\ref{sec:profiling}), static operator-type heuristics cannot generalise across microcontrollers, so placement must instead be driven by each board's measured cost profile. The CPU-to-GE clock ratio shifts this balance further (Figure~\ref{fig:panels}d). Doubling the CPU clock relative to the GE clock roughly halves the GE's speedup per multiply-accumulate, and on the RA8P1, offloading stops paying off once the CPU runs more than roughly twice as fast as the GE.

\fakepar{Different optimisation objectives require distinct placement plans} For VWW on the Apollo4, the latency-optimal plan offloads 12 layers, compared to 6 for the energy-optimal plan, for only about 5\,\% lower latency. That modest speedup comes at a steep energy cost, since the latency plan consumes roughly one-quarter more energy than CPU-only execution, whereas the energy plan saves roughly one-fifth (predicted). The plan that frees the most CPU time offloads 14 layers and consumes roughly one-third more energy than CPU-only execution. Because each additional offloaded layer keeps both the GE and shared memory powered while the CPU still prepares and combines its data, minimising latency or CPU utilisation directly conflicts with minimising system energy.

\subsection{Inference Alongside the Display}
\label{sec:eval:cpu}

\fakepar{Running inference alongside the UI}
\label{sec:eval:display}
In applications with a screen, the GE also draws the user interface (UI). A GE runs each command list to completion, so when inference is offloaded, the lists must be sized for both the UI and the model. A model list that runs too long delays the next UI frame, while very short lists add submission overhead to the model. Similar trade-offs were explored on mobile GPUs, by splitting DNNs into chunks that run in the time left between rendered frames~\cite{yi2020heimdall}. On our MCUs, the GE draws a watch-face UI in 2 to 4\,ms, which leaves about 30\,ms per frame at 30\,fps. All our GE steps fit in this window (Appendix~\ref{app:steps}). At higher frame rates, a few large convolutions on the slowest GEs take longer and can be tiled into smaller command lists.

\begin{figure}[t]
  \centering
  \includegraphics[width=0.8\columnwidth]{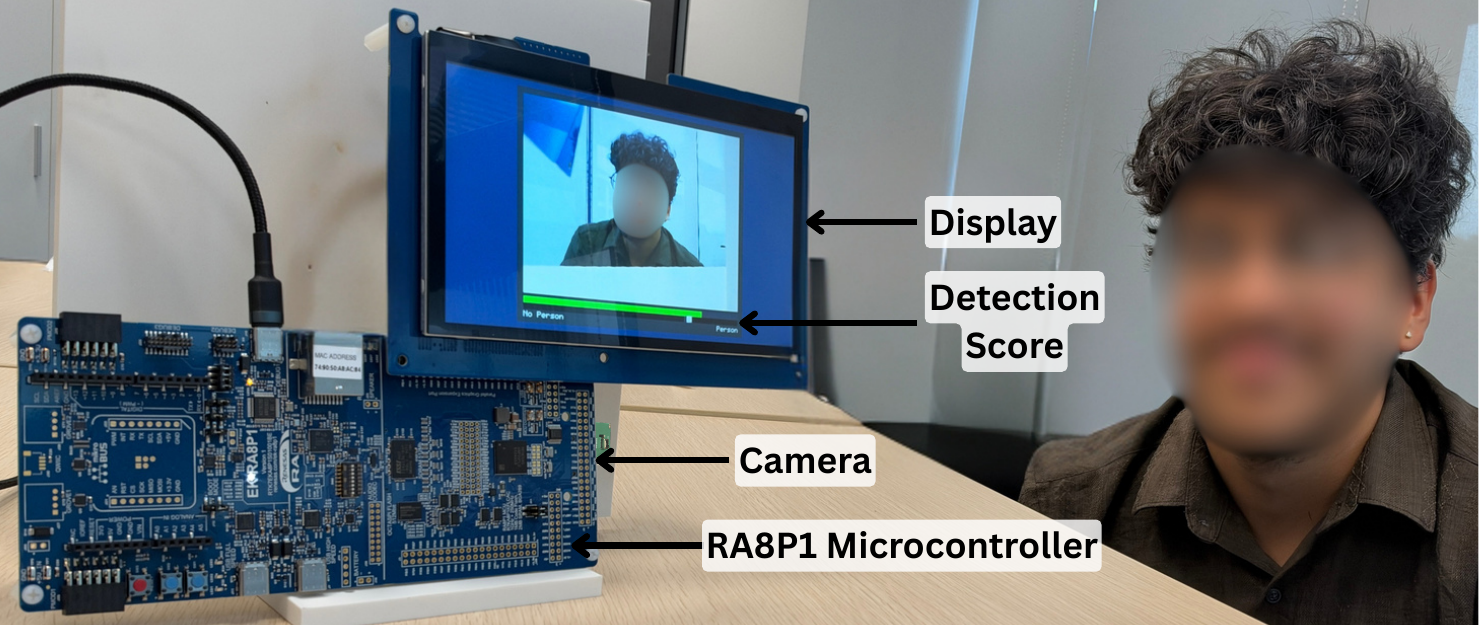}\\[2pt]
  \includegraphics[width=\columnwidth]{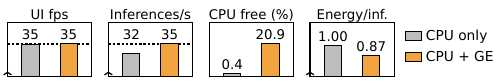}
  \vspace{-6mm}
  \caption{(a) The prototype: an RA8P1 board with a camera and a display. (b) PD on the live camera feed at 35 inferences per second while the GE draws a 35\,fps UI on the RA8P1 (CPU and GE at 250\,MHz): UI frame rate, inferences per second, share of time the CPU is free, and energy per inference relative to CPU-only execution. Dashed: the target of 35 per second. The axes of the frame-rate, inference and energy panels do not start at zero. Measured.}
  \label{fig:display}
  \vspace{-4mm}
\end{figure}

\fakepar{Prototype} We test this with PD on the RA8P1 using a camera and a display (Figure~\ref{fig:display}a). The GE draws the UI and a camera preview with the detection result at 35\,fps (the panel's maximum refresh rate), while detection runs on the camera feed at 35\,Hz (once every 28.6\,ms). The camera writes each frame to memory once; the GE reads it there to draw the UI, and prepares the model's input from a copy of the same frame, avoiding a CPU preprocessing step. When a UI frame is due, a small scheduler prioritises the GE to the UI as soon as the running command list finishes. For this reason, the model uses small command lists of about 1\,ms. We compare running the model on the CPU alone, as today's devices would do, with offloading computation to the GE.

Offloading does not delay the display: the UI stays at 35\,fps, and every UI frame is drawn within 4.3\,ms of its due time, the same as in the CPU-only baseline. At the same time, inference runs at the set rate of 35\,Hz, whereas the CPU-only baseline reaches only 32\,Hz, even without the UI. Offloading also lowers the CPU's busy time from 99.6\,\% to 79\,\% and the energy per inference by 13\,\% (Figure~\ref{fig:display}b).

However, sharing the GE also has costs. While the UI is drawn, inference takes 11\,\% longer than without it, although it still finishes sooner than in the CPU-only baseline. Since the camera, the GE and the display controller share the memory, slow memory access can starve the display: with the clocks at 96\,MHz, the panel flickered because of slow memory access, not because of the GE.

\subsection{Use Case:  Smart Glasses}
\label{sec:eval:usecase}
\label{sec:usecase}
\label{sec:eval:npu}

\begin{figure}[t]
  \centering
  \includegraphics[width=\columnwidth]{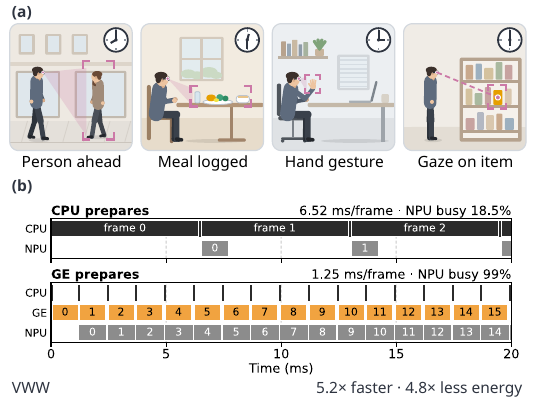}
  \vspace{-6mm}
  \caption{Always-on vision on smart glasses. (a) A day with the glasses: the camera and a vision model run on every frame, all day, noticing a person ahead, logging a meal, reading a hand gesture and following the wearer's gaze. (b) Pipelined VWW measured on the RA8P1 at 96\,MHz: when the CPU prepares each frame, the NPU waits most of the time; when the GE prepares it, the NPU is almost always busy and the CPU only starts the GE and the NPU.}
  \label{fig:usecase}
  \vspace{-4mm}
\end{figure}

\fakepar{Motivation} Smart glasses are expected to see what their wearer sees and to respond without being asked, for example, by recognising a person, an object or a gesture in front of them. This requires a camera and a vision model that run continuously. Glasses, however, carry only a small battery, and the whole device has to fit a budget of a few hundred milliwatts or less~\cite{naderiparizi2017glimpse,lee2025aria2}. Many lightweight glasses therefore rely on a single low-power MCU rather than an application processor~\cite{ambiq_thinkar_ailens_2025,brilliant_halo_hw_2025}. Such chips increasingly combine a CPU with a small NPU for the vision model, and with a GE for the display. The glasses' display shows short notifications and is off most of the time, so the GE is idle for almost the whole day. Every frame the camera captures must still be cropped, resized and converted before the NPU can use it. Vendor examples let the GE resize the frame or convert its colour format, but left the conversion to the model's input format, and often the resizing, to the CPU~\cite{renesas_ra8d1_blog_2023,st_um2611_2021,nxp_an13924_2023} (Figure~\ref{fig:usecase}).

\fakepar{Setup} We evaluate this design on the RA8P1 and the STM32, which combine a Cortex-M CPU, an NPU and a 2D GE, the same kind of components as the MCUs in current smart glasses~\cite{alif_halo_b1_2025,st_metabounds_stm32n6_2025,alif_everysight_2026}. Each camera frame is cropped, resized and converted to the input of the VWW model, which detects whether a person is in view and runs on the NPU (Figure~\ref{fig:usecase}b). We compare two ways of preparing each frame: on the CPU, and on the GE using the drawing operations of \S\ref{sec:layers}. The GE produces the required NPU input, and the CPU only starts the GE and the NPU. In both cases, the NPU runs the same model, and frame preparation is pipelined with inference.

\fakepar{Results} At 96\,MHz on the RA8P1, with the CPU preparing frames, the NPU remains idle most of the time, as preparation takes longer than inference. When the GE prepares frames, preparation completes more than 5$\times$ faster, and the NPU is busy 99\,\% of the time instead of 18.5\,\%. The pipeline processes 5.2$\times$ more frames per second. While running this much faster, the CPU is free 96\,\% of the time instead of almost never, leaving room for sensing, communication or sleep. The energy spent on the work itself, above the power the chip draws while the CPU waits, falls by about 3$\times$ per frame, with the CPU at 96\,MHz and at 1\,GHz. Including that waiting power, a frame costs 4.8$\times$ less energy at 96\,MHz and 2.1$\times$ less at 1\,GHz. At 96\,MHz, the GE path even uses less energy per frame than the CPU path at 1\,GHz, so the chip can keep a low clock without paying for it in energy. The STM32 shows similar trends, with the GE path processing 2.4$\times$ more frames per second at 96\,MHz.

%% file: sections/discussion.tex
\section{Discussion}
\label{sec:discussion}

\fakepar{Beyond Smart Glasses} The reasoning of our smart-glasses case applies to other wearables that pair a mostly idle display with continuous sensing, such as smartwatches with cameras or devices that wake a larger processor only when something relevant appears. The gain is largest when the CPU would otherwise prepare the data for an accelerator, and smallest for small models that the CPU runs quickly on its own.

\fakepar{GE-Aware Training} Accounting for a GE's arithmetic during training offers another way to reduce accuracy loss from offloading. In our experiments, a conventionally trained MobileNet model for VWW lost about three percentage points of accuracy when offloaded. Retraining with the GE's arithmetic in the loop restored accuracy to the CPU-only baseline.

\section{Conclusion}
\label{sec:conclusion}

We showed that the idle graphics engines of display-capable MCUs can execute parts of DL models. We characterised five GEs on four MCUs, mapped common DL layers to drawing operations, and built a compiler that splits models using measured costs and an accuracy tolerance. Across eight models, board-average gains are 1.16--1.47$\times$ in speed, 1.17--1.30$\times$ in energy and 1.28--1.80$\times$ in CPU busy time; a prototype meets display deadlines during offload, and GE frame preparation raises NPU pipeline throughput by 5.2$\times$, all without additional hardware on the chip.

%% file: sections/appendix.tex
\section{Clock Configurations}
\label{app:clocks}

The GE and the CPU of each MCU run on clocks that come from the same clock tree but can differ in frequency. This appendix lists the clock sources of each GE and the CPU and GE clock pairs that we measured or observed (Table~\ref{tab:clocks}).

\fakepar{Apollo4} The Apollo4 has no phase-locked loop (PLL). Its main clock is an internal 96\,MHz oscillator, and a second internal oscillator, an external crystal and low-frequency oscillators serve other blocks. The CPU runs at 96\,MHz in its low-power mode or at 192\,MHz in its high-performance mode. The GE runs at about 96\,MHz in both modes. We inferred this frequency from the measured fill and blend rates, because the GE has no clock register and the software development kit offers no way to change its clock.

\fakepar{RA8P1} The RA8P1 derives its clocks from a 24\,MHz crystal through a PLL. The GE has no clock of its own and runs on the system clock ICLK, which has a documented maximum of 250\,MHz. We used two configurations. In the first, the CPU and ICLK both run at 96\,MHz, so the GE also runs at 96\,MHz. In the second, which is the default configuration of the vendor's software, the CPU runs at 1\,GHz and ICLK, and with it the GE, runs at 250\,MHz.

\fakepar{ESP32} The PPA and the 2D-DMA engine that feeds it run on the system clock SYS\_CLK, which the reference manual limits to 200\,MHz. The CPU can run at 360, 180, 90, 40 or 20\,MHz. We read back the clock dividers at three CPU clocks. SYS\_CLK is 180\,MHz when the CPU runs at 360\,MHz or at 180\,MHz, and 90\,MHz when the CPU runs at 90\,MHz. A fixed PPA job accordingly takes the same time at the first two CPU clocks and twice as long at the third.

\fakepar{STM32} The STM32 derives its clocks from an internal 64\,MHz oscillator through a PLL, and separate dividers set the CPU clock and the system bus clock. Neither GE has a clock of its own: STM32-NC runs on the AXI bus clock, and STM32-D2D runs on the AHB bus clock, which is divided from the AXI clock. We used two configurations, both read back from the clock registers. In the first, the CPU and both bus clocks run at 96\,MHz, so both GEs run at 96\,MHz. In the second, the vendor's template, the CPU runs at 600\,MHz, the AXI clock at 400\,MHz and the AHB clock at 200\,MHz.

\begin{table}[H]
  \caption{CPU and GE clock pairs that we measured or observed, in MHz. \textsuperscript{a}Inferred from measured rates; the GE has no clock register.}
  \label{tab:clocks}
  \footnotesize
  \begin{tabular}{@{}llll@{}}
    \toprule
    GE & GE clock source & CPU & GE \\
    \midrule
    Apollo4 & internal oscillator\textsuperscript{a} & 96 / 192 & 96 / 96 \\
    RA8P1 & ICLK (from PLL) & 96 / 1000 & 96 / 250 \\
    ESP32 & SYS\_CLK & 360 / 180 / 90 & 180 / 180 / 90 \\
    STM32-NC & AXI bus clock & 96 / 600 & 96 / 400 \\
    STM32-D2D & AHB bus clock & 96 / 600 & 96 / 200 \\
    \bottomrule
  \end{tabular}
\end{table}

\section{Single Drawing Operations}
\label{app:ops}

\begin{figure*}[h]
  \centering
  \includegraphics[width=\textwidth]{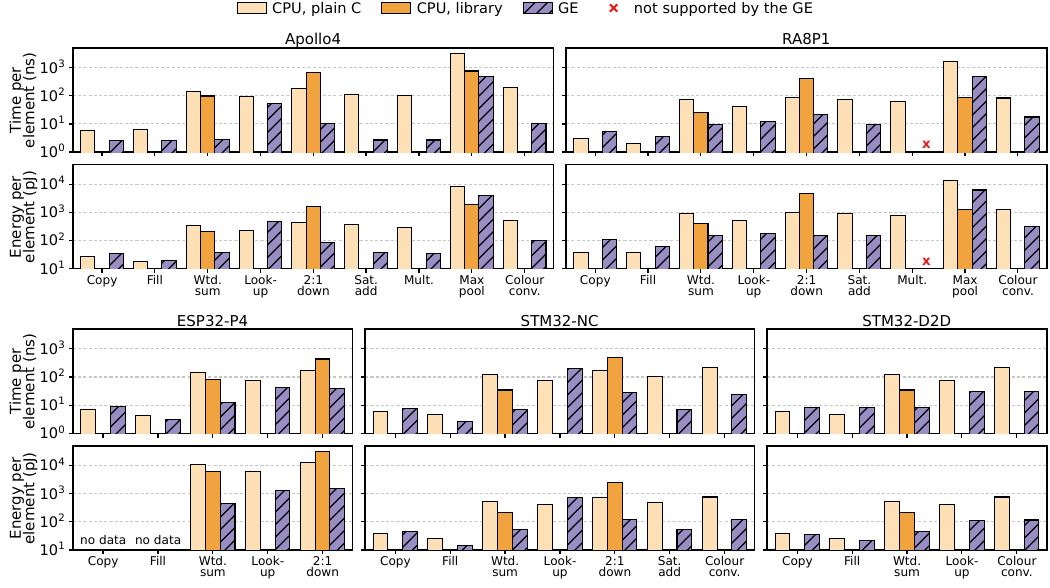}
  \vspace{-6mm}
  \caption{Time and energy per element of single drawing operations on the GE and of the equivalent CPU code, plain C and the optimised library, with CPU and GE at 96\,MHz (90\,MHz on the ESP32). Energy: above the power of the CPU waiting in WFI. $\times$: not supported by the GE.}
  \label{fig:app-ops}
  \vspace{-4mm}
\end{figure*}

Figure~\ref{fig:app-ops} compares the time and energy per element of each drawing operation on the five GEs with the equivalent CPU code in plain C and, where available, with the optimised library. Whenever a GE supports an arithmetic operation (multiply-accumulate, addition, multiplication, colour conversion, resampling or table lookup), it is faster than the CPU. The exception is the table lookup on STM32-NC, which takes about 2.5 times as long as on the CPU. The CPU is faster for plain copies on every board except the Apollo4, for fills on the RA8P1 and STM32-D2D, and for max pooling on the RA8P1. In energy, the GE also saves for multiply-accumulates, resampling, saturating additions, multiplications and colour conversion on every GE, but it uses more energy than the CPU for table lookups on the Apollo4 and STM32-NC and for max pooling on the Apollo4 and RA8P1.

\section{Constant Multiplication via Alpha Blending}
\label{app:approx_alpha_blend}

The GEs of the ESP32 and STM32-D2D cannot multiply an image by a constant colour (Table~\ref{tab:ops}), but they support alpha blending, $F = \alpha S + (1-\alpha) D$, which is Eq.~\ref{eq:blend} with $S_f = \alpha$ and $D_f = 1 - \alpha$. An alpha blend mixes the source $S$ into the destination $D$ instead of adding it, so a chain of alpha blends computes a weighted average instead of a weighted sum~\cite{porter1984compositing}. To average the shifted views $x_k$ with weights of magnitude $|w_k|$, we copy the first view into the destination and blend in each following view $x_k$ with
\begin{equation}
  \alpha_k = \frac{|w_k|}{\sum_{j \le k} |w_j|},
\end{equation}
its weight's share of all weights blended in so far. After the last view, the destination holds the weighted average of the views. Since $\alpha_k$ and every intermediate result are rounded to 8 bits, this chain gives an approximation of the average. The rest of the computation is the same as for constant-colour blends (\S\ref{sec:mappings}): positive and negative weights are averaged into separate images, and the CPU combines them, scaling each by the sum of its weight magnitudes.

\section{Rounding and Overflow}
\label{app:rounding}

\begin{figure}[t]
  \centering
  \includegraphics[width=\columnwidth]{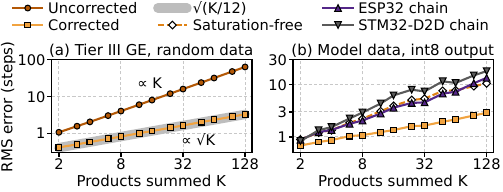}
  \vspace{-6mm}
  \caption{Numerical error when summing $K$ products, using simulation that reproduces the GEs' integer arithmetic. RMS error: root-mean-square error against the CPU result, in 8-bit steps. (a) Error on random inputs before and after bias correction. (b) Error in the requantised 8-bit output for sums constructed from weights and activations of four models, on outputs that do not saturate.}
  \label{fig:rounding}
  \vspace{-4mm}
\end{figure}

This appendix shows how we limit the rounding and overflow errors of multiply-accumulate layers (\S\ref{sec:precision}) and how large the remaining errors are.

\fakepar{Rounding} Without correction, the error of a sum of $K$ products on random inputs grows to about $K/2$ steps (Figure~\ref{fig:rounding}a). Because this average loss is predictable, we estimate it for each output channel on calibration data, sample inputs supplied with the model (\S\ref{sec:compiler}), and remove it through the bias. Let $p_k$ be the exact product of tap $k$ in integer steps of the destination, $x_k(c_k+1)/256$ on the Apollo4 and STM32-NC and $x_k c_k/255$ on the RA8P1. The GE adds $\lfloor p_k \rfloor$, so it drops the fractional part $e_k = p_k - \lfloor p_k \rfloor$, with $0 \le e_k < 1$. If $e_k$ is spread evenly over $[0,1)$, it has mean $1/2$ and variance
\begin{equation}
  \operatorname{Var}(e_k) = \int_0^1 \Bigl(e - \tfrac{1}{2}\Bigr)^2 \, de = \frac{1}{12}.
\end{equation}
The bias correction removes the mean. If the dropped parts of the $K$ products are independent, their variances add, so the corrected RMS error is approximately $\sqrt{K/12}$, about two steps at $K = 48$ in the random-input experiment (Figure~\ref{fig:rounding}a). On model data, the alpha-blend chains of the ESP32 and STM32-D2D show larger errors, and STM32-D2D, which truncates each blend, adds a systematic offset compared with the ESP32 (Figure~\ref{fig:rounding}b).

\fakepar{Overflow} We consider two scales for each output channel. The finer scale uses as much of the 8-bit range as possible for individual weights, but may cause saturation. The saturation-free scale keeps the positive and negative constant sums at or below 255, preventing saturation for any input but reducing weight resolution. On model data, the saturation-free scale increases the error of non-saturated outputs from one--two steps (Corrected) to two--eight steps (Saturation-free) for 8 to 48 products (Figure~\ref{fig:rounding}b). With the finer scale, at most 2.5\% of outputs saturate after a ReLU, as most inputs are zero or small. We therefore use the finer scale after a ReLU and otherwise the one with lower error on calibration data.

\fakepar{Remaining Error} In the evaluated models, the layers on the GE sum at most 49 products, with a median of 9. At the median, the RMS output error is about one step for the tier III GEs and two to three steps for the alpha-blend chains; near the maximum, it grows to about two steps for the tier III GEs and seven to twelve for the chains (Figure~\ref{fig:rounding}b).

\section{Bounded-Mode Search}
\label{app:search}

Algorithm~\ref{alg:plan} lists the bounded-mode search of \S\ref{sec:split}. It starts from the exact-mode plan, which always passes the accuracy check. In each try, the MILP proposes the cheapest plan under the current cuts. A plan that passes the check becomes the new best plan; a plan that fails adds a cut that excludes its combination of approximate variants. The search ends when the solver proves that no cheaper plan remains, when no candidate is left, or when the tries run out.

\begin{algorithm}[h]
  \caption{Bounded-mode search for objective $J$.}
  \label{alg:plan}
  \footnotesize
  \begin{algorithmic}[1]
    \Require feasible exact-mode plan $x^0$, calibration check, number of tries
    \State $x^\star\gets x^0$
    \While{tries remain}
      \State Seek a plan $x$ with $J(x)<J(x^\star)$ under the current cuts
      \If{a candidate $x$ is available}
        \If{$x$ passes the calibration check}
          \State $x^\star\gets x$
        \Else
          \State Exclude only the combination of approximate variants in $x$
        \EndIf
      \EndIf
      \State \textbf{if} the solver proves no cheaper plan remains \textbf{then return} $x^\star$
      \State \textbf{if} no candidate is available \textbf{then break}
    \EndWhile
    \State \Return $x^\star$
  \end{algorithmic}
\end{algorithm}

\section{Predicted and Measured Gains}
\label{app:predmeas}

\begin{figure}[h]
  \centering
  \includegraphics[width=\columnwidth]{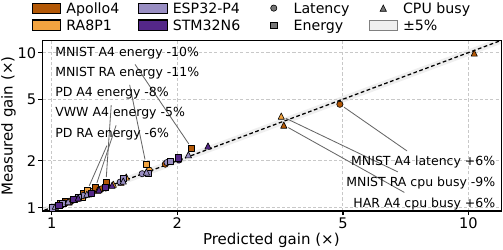}
  \vspace{-6mm}
  \caption{Gain predicted by the cost model against the measured gain for every plan of Figure~\ref{fig:e2e} that uses the GE: latency and energy of the energy plans, and CPU busy time of the CPU-busy plans. Energy is measured on the chip supply for the Apollo4 and RA8P1 and on the whole board for the ESP32 and STM32. Dashed: perfect prediction; grey: within 5\,\%; labelled: plans outside it.}
  \label{fig:predmeas}
  \vspace{-4mm}
\end{figure}

Figure~\ref{fig:predmeas} shows the prediction error of each plan. The mean absolute error is 1.0\,\% for latency, 2.8\,\% for energy and 1.5\,\% for CPU busy time. The largest errors, 6.0, 11.4 and 8.6\,\%, all occur for MNIST, whose gains are the largest.

\section{Duration of GE Steps}
\label{app:steps}

A command list runs to completion, so a GE step of a model delays the next UI frame by up to its own duration. Figure~\ref{fig:steps} shows the duration of every GE step in the plans of all models on each GE, with the CPU and the GEs at 96\,MHz (90\,MHz on the ESP32). All steps finish within the time left per frame at 30\,fps after the GE draws the UI.

\begin{center}\begin{minipage}{\columnwidth}\centering
  \includegraphics[width=0.5\columnwidth]{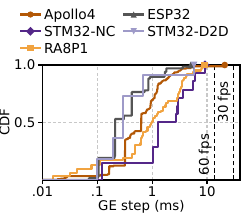}
  \vspace{-2mm}
  \captionof{figure}{Duration of the GE steps of all plans of all models. Dashed: time left per frame after the GE draws the UI, at 60 and 30\,fps.}
  \label{fig:steps}
\end{minipage}\end{center}

\section{Compile Cost}
\label{app:compile}
Table~\ref{tab:compile-cost} lists the compile time per model. Exact mode compiles every model in at most 2\,min. Bounded mode takes a few seconds to 29\,min, longest for VWW, YAMNet and YOLOv5n.

\input{figures/eval/e8_compile}

%% file: figures/eval/e8_compile.tex
\begin{table}[H]
\centering\footnotesize
\setlength{\tabcolsep}{1.5pt}
\caption{Compile time per model and board in bounded mode (exact mode in parentheses). $^{\ddagger}$: times of all models except MNIST and HAR are from runs with several compiles in parallel; all other times are one compile at a time. Host: Intel Xeon E5-2620~v3.}
\label{tab:compile-cost}
\begin{tabular*}{\columnwidth}{@{\extracolsep{\fill}}l llll@{}}
\toprule
Model & \begin{tabular}[t]{@{}l@{}}Apollo4\\Plus$^{\ddagger}$\end{tabular} & RA8P1$^{\ddagger}$ & ESP32-P4 & STM32N6$^{\ddagger}$ \\
\midrule
VWW & \begin{tabular}[t]{@{}l@{}}29.0\,min\\(14\,s)\end{tabular} & \begin{tabular}[t]{@{}l@{}}10.8\,min\\(11\,s)\end{tabular} & \begin{tabular}[t]{@{}l@{}}84\,s\\(8\,s)\end{tabular} & \begin{tabular}[t]{@{}l@{}}6.3\,min\\(12\,s)\end{tabular} \\[1pt]
PD & \begin{tabular}[t]{@{}l@{}}2.7\,min\\(14\,s)\end{tabular} & \begin{tabular}[t]{@{}l@{}}3.0\,min\\(8\,s)\end{tabular} & \begin{tabular}[t]{@{}l@{}}83\,s\\(8\,s)\end{tabular} & \begin{tabular}[t]{@{}l@{}}2.5\,min\\(12\,s)\end{tabular} \\[1pt]
Gaze & \begin{tabular}[t]{@{}l@{}}5.2\,min\\(8\,s)\end{tabular} & \begin{tabular}[t]{@{}l@{}}4.9\,min\\(14\,s)\end{tabular} & \begin{tabular}[t]{@{}l@{}}16\,s\\(10\,s)\end{tabular} & \begin{tabular}[t]{@{}l@{}}7.9\,min\\(8\,s)\end{tabular} \\[1pt]
YOLOv5n & \begin{tabular}[t]{@{}l@{}}12.1\,min\\(2.0\,min)\end{tabular} & -- & \begin{tabular}[t]{@{}l@{}}25.5\,min\\(1.7\,min)\end{tabular} & -- \\[1pt]
YAMNet & \begin{tabular}[t]{@{}l@{}}16.9\,min\\(5\,s)\end{tabular} & \begin{tabular}[t]{@{}l@{}}17.4\,min\\(6\,s)\end{tabular} & \begin{tabular}[t]{@{}l@{}}79\,s\\(5\,s)\end{tabular} & \begin{tabular}[t]{@{}l@{}}4.8\,min\\(6\,s)\end{tabular} \\[1pt]
MiniResNet & \begin{tabular}[t]{@{}l@{}}3.8\,min\\(6\,s)\end{tabular} & \begin{tabular}[t]{@{}l@{}}2.2\,min\\(7\,s)\end{tabular} & \begin{tabular}[t]{@{}l@{}}5.1\,min\\(6\,s)\end{tabular} & \begin{tabular}[t]{@{}l@{}}5.6\,min\\(7\,s)\end{tabular} \\[1pt]
MNIST & \begin{tabular}[t]{@{}l@{}}19\,s\\(8\,s)\end{tabular} & \begin{tabular}[t]{@{}l@{}}20\,s\\(7\,s)\end{tabular} & \begin{tabular}[t]{@{}l@{}}10\,s\\(6\,s)\end{tabular} & \begin{tabular}[t]{@{}l@{}}19\,s\\(7\,s)\end{tabular} \\[1pt]
HAR & \begin{tabular}[t]{@{}l@{}}11\,s\\(6\,s)\end{tabular} & \begin{tabular}[t]{@{}l@{}}6\,s\\(5\,s)\end{tabular} & \begin{tabular}[t]{@{}l@{}}4\,s\\(4\,s)\end{tabular} & \begin{tabular}[t]{@{}l@{}}8\,s\\(6\,s)\end{tabular} \\[1pt]
\bottomrule
\end{tabular*}
\end{table}